\let\latexaddtocontents\addtocontents
\documentclass[submitting, floatfix, onecolumn]{nst}
\let\addtocontents\latexaddtocontents
\usepackage{natbib}
\usepackage{subfigure,dcolumn}
\usepackage[T2A,T1]{fontenc}
\usepackage[english]{babel}
\usepackage{color}
\usepackage{listings}
\usepackage{textcomp,mathcomp}
\usepackage{comment}
\usepackage{lineno}
\usepackage{booktabs}
\usepackage{multirow}
\let\footnote\relax

\let\textcite\relax

\let\citeauthor\relax
\let\citeyear\relax
\expandafter\let\csname
ver@natbib.sty\endcsname\relax

\usepackage[printonlyused,nohyperlinks]{acronym}
\let\linenumbers\relax 

\usepackage[
    backend=biber,
    bibencoding=utf8,
    style=numeric-comp,
    giveninits=true,
    autolang=other, 
    sorting=none,
    doi=true, isbn=false, eprint=false, url=false, date=year, 
    maxcitenames=3,
    mincitenames=3,
    maxbibnames=3,
    minbibnames=3,
]{biblatex}
\usepackage{csquotes}
\renewbibmacro{in:}{}
\begin{document}
\makeatletter
\clearpage
\@twocolumnfalse
\columnwidth=\textwidth
\hsize=\columnwidth
\linewidth=\columnwidth
\makeatother

\renewcommand{\bibliography}[1]{}

\title{Development of the Near-real-time Data Quality Monitoring Software for the JUNO experiment}

\author{Ji-Ze Yang}
\affiliation{School of Physics, Sun Yat-sen University, Guangzhou 510275, China}
\author{Hao-Jie Dong}
\affiliation{Institute of High Energy Physics, Chinese Academy of Sciences, Beijing 100049, China}
\affiliation{ School of Energy and Power Engineering, Xi'an Jiaotong University, Xi'an 710049, China}
\author{Kai-Xuan Huang}
\affiliation{University of Chinese Academy of Sciences, Beijing 100049, China}
\author{Dmitrii Shpotya}
\affiliation{Joint Institute for Nuclear Research, Dubna, Russia}
\author{Bo-Wen Shi}
\affiliation{School of Physics, Sun Yat-sen University, Guangzhou 510275, China}
\author{Shu Zhang}
\affiliation{School of Physics, Sun Yat-sen University, Guangzhou 510275, China}
\author{Yu-Mei Zhang}
\affiliation{Sino-French Institute of Nuclear Engineering and Technology, Sun Yat-sen University, Zhuhai 519082, China}
\author{Yury Malyshkin}
\affiliation{GSI Helmholtzzentrum f$\ddot{u}$r Schwerionenforschung GmbH, Planckstr. 1, D-64291 319 Darmstadt, Germany}
\author{Zhi-Yuan Chen}
\email[Zhi-Yuan Chen ] {chenzhiyuan@nju.edu.cn}
\affiliation{Nanjing University, Nanjing 210093, China}
\affiliation{Institute of High Energy Physics, Chinese Academy of Sciences, Beijing 100049, China}
\author{Zheng-Yun You}
\email[Zheng-Yun You ] {youzhy5@mail.sysu.edu.cn}
\affiliation{School of Physics, Sun Yat-sen University, Guangzhou 510275, China}

\begin{abstract}

The Jiangmen Underground Neutrino Observatory~(JUNO), a large neutrino experiment in southern China, has the primary goal of determining the neutrino mass ordering and precisely measuring neutrino oscillation parameters, while it also aims to study geoneutrinos, atmospheric neutrinos, solar neutrinos, and supernova neutrinos. JUNO has completed detector commissioning and been taking physics data since August 26, 2025. The near-real-time Data Quality Monitoring~(DQM) system is critical for data collection, data quality control, and data analysis in high-energy physics experiments. In this paper, we introduce the JUNO near-real-time DQM system, including its design, development, and deployment tailored to the requirements of the JUNO experiment. This work illustrates the essential role of the near-real-time DQM system in JUNO: it enables on-duty shifters to promptly identify data-quality anomalies and mitigate issues prior to physics analyses.

\end{abstract}

\keywords{JUNO, neutrino, data quality}
\maketitle

\section{Introduction}

The Data Quality Monitoring~(DQM) systems are core components of large-scale high-energy physics experiments, which are responsible for near-real-time evaluation of data validity, monitoring of detector operating status, and satisfying the requirements of processing massive continuous data during data acquisition. Domestically, the Beijing Spectrometer III~\cite{SUN2012BESIII_DQM,JI2019BESIII_DQM}~(BESIII) has established a dedicated DQM system to realize synchronous raw data ingestion, sampling reconstruction, result visualization, and automatic abnormal alarm functions. The Performance Quality Monitoring~\cite{LIU2014DayaBay_DQM,Liu:2014lxa}~(PQM) system of the Daya Bay Reactor Neutrino Experiment executes fast reconstruction on data streams from multiple detector halls  via dedicated algorithms and web-based result display. Internationally, the Compact Muon Solenoid~(CMS) experiment at the European Organization for Nuclear Research~(CERN) Large Hadron Collider~(LHC) is equipped with a dual-mode DQM system~\cite{BATINKOV2013CMS_DQM,DEGUIO2014CMS_DQM}~(online and offline), which respectively performs  near-real-time monitoring and in-depth processing of full-statistics data, with all results displayed through the network. DQM systems typically adopt technologies including  near-real-time data reception, fast reconstruction, automated analysis, and web-based visualization, replacing manual operations to implement full-process data quality control and providing support for high-precision physics research.

The Jiangmen Underground Neutrino Observatory~\cite{JUNO2015CDR,Cerna:2020cvs,Forero:2021lax,ABUSLEME2022JUNO,Guo:2022twe,CERRONE2024JUNO,JUNO:2025gmd}~(JUNO) is located in Kaiping, Jiangmen, Guangdong Province, China, approximately 53~km from the Yangjiang and Taishan nuclear power plants. The JUNO experiment pursues multiple cutting-edge scientific goals, including the observation and study of supernova neutrinos~\cite{JUNO:2015zny,JUNO:2022lpc,Lombardo:2024lgt}, atmospheric neutrinos, solar neutrinos~\cite{Franklin:2023diy,JUNO:2023zty,Pelicci:2025dzt}, and geoneutrinos~\cite{JUNO:2025sfc}. Its primary mission is to precisely measure neutrino oscillation parameters and determine the neutrino mass ordering via reactor neutrino oscillations~\cite{AN2016Neutrino,Dobrev:2025crc,JUNO:2024jaw,Dolzhikov:2025wkr}. The experiment is designed to operate for 20--30~years. Benefiting from its large detector volume and tens of thousands of photomultiplier tubes~(PMTs)~\cite{JUNO:2023ete,PENG2025PMT,Luo:2025fbx,JUNO:2026nzc}, JUNO will generate an enormous volume of physics data during operation. Near-real-time monitoring and rapid analysis of data quality are therefore critical to the stable and reliable operation of the experiment.

In this study, we design and implement a dedicated near-real-time DQM system for the JUNO experiment, which constitutes an integral part of JUNO’s comprehensive data quality validation framework. To ensure the efficiency and availability of raw data collected by JUNO, data quality efforts need to cover two core tiers of requirements. The first is rapid assessment of overall data quality, so as to promptly identify instabilities and detector failures during data acquisition. The second is fine-grained data quality evaluation, which further guarantees the reliability of data used for physics analyses through full-statistics validation and in-depth multi-dimensional analysis. The near-real-time DQM system is developed to address the first-tier demand for rapid quality judgment. The system adopts an event sampling and fast reconstruction~\cite{Liu:2018fpq,Qian:2021vnh} approach: it reconstructs a tunable fraction (typically 5\% or 10\%) of the collected events within a short period, automatically generates standardized visualized monitoring results, and presents them centrally via a dedicated web platform. This enables on-duty shift operators to promptly assess data quality status and detect potential anomalies during data acquisition in a timely manner. It complements the offline fine-grained validation layer to form a complete data quality workflow for JUNO.

The remainder of this study is structured as follows: Sect.~\ref{sec:Motivation and Requirements} describes the motivation and requirements of the near-real-time DQM system for the JUNO experiment. Sect.~\ref{sec:Software Framework and Architecture} introduces the architecture and functionalities of the system. Sect.~\ref{sec:Design and Implementation of the Web Platform} presents the web-based visualization platform of the system. Sect.~\ref{sec:Performance} discusses the software and hardware performance of the system.

\section{Motivation and Requirements}
\label{sec:Motivation and Requirements}

The near-real-time DQM system aims to provide near-real-time data quality monitoring, and supports the monitoring of data quality and detector performance at two granularities: the channel level and the finely reconstructed event level. To minimize processing latency, the system adopts an event-level sampling strategy: all raw data files are processed, while within each file only a tunable fraction of the events is reconstructed, which reduces the computing load while preserving sufficient statistics for monitoring. The key requirements for system development stem from the inherent operational characteristics of the JUNO experiment.

The detector is installed in an underground hall at a depth of about 700~m, and mainly consists of a central detector, a water pool detector, and a top tracker detector, among which the central detector serves as the key component. The central detector is a hollow acrylic sphere with an effective diameter of approximately 35~m, filled with 20~kilotons of liquid scintillator~\cite{Shao:2026cir,Ling:2026vse}. More than 17\,000 20-inch PMTs and over 25\,000 3-inch PMTs are arranged inside the central detector. The water pool detector is equipped with more than 2000 20-inch PMTs, aiming to detect cosmic muons and suppress environmental background radiation. The top tracker detector~\cite{JUNO:2023cbw,Sandanayake:2024nbi}, constructed with plastic scintillators, enables high-precision measurement of muon tracks.

The huge structure of the detector and tens of thousands of PMTs determine that JUNO will generate massive volumes of raw data during operation. At the JUNO site, the online Data Acquisition~(DAQ)~\cite{Li:2018atk,Chen:2025phw,Wu:2025axf,Li:2018atk,Peng:2025wsp} system reads out data such as waveforms, timing and charge at a rate of approximately 40~GB/s. After software triggering and online event classification, the data rate is reduced to 60~MB/s through compression. The data are then transmitted to the Institute of High Energy Physics~(IHEP) via a dedicated network and stored on disk for processing by the near-real-time DQM system. It is estimated that the near-real-time DQM system receives approximately 2~PB of raw data per year and reconstructs a fraction of it (typically 5\% or 10\%). Accordingly, the capability to handle massive data constitutes a critical design requirement and technical challenge of this system.
In addition, rapid and near-real-time assessment of data quality constitutes one of the major challenges and difficulties for the near-real-time DQM system. The system is required to complete the reconstruction of the events of a run within one hour, which is achieved by reconstructing only a sampled fraction of the events, and to provide quality evaluation results within 15 minutes after the reconstruction on a dedicated web platform.

\section{Software Framework and Architecture}
\label{sec:Software Framework and Architecture}
\begin{figure}[!htb]
	\centering
\includegraphics[width=0.8\hsize]{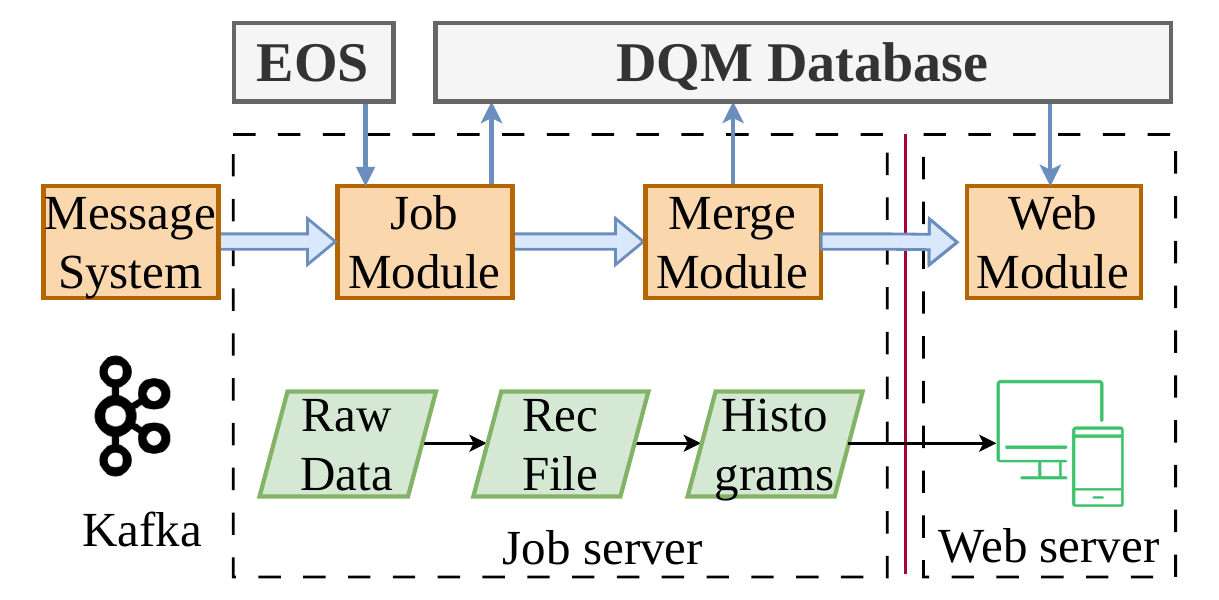}
	\caption{Near-real-time DQM System Framework. The system is built upon the Kafka message system and deployed across two independent servers: the job server and the web server, which are separated by a firewall. The orange boxes represent the processing steps of data in each functional module of the system, while the green boxes illustrate the data flow pipeline.}
    \label{fig:dqm_framework}
\end{figure}

\subsection{Overall Architecture}
Figure~\ref{fig:dqm_framework} illustrates the schematic diagram of the near-real-time DQM framework~\cite{HUANG2025JUNO_DQM}. The near-real-time DQM system adopts a modular layered design consisting of three independent yet collaborative core functional modules: the on-site event data fast-reconstruction pipeline, the quality monitoring subsystem, and the database. Deployed on dedicated job servers, the on-site event data fast-reconstruction pipeline undertakes all core computing tasks covering message listening, automated generation, submission and execution of jobs for fast event reconstruction, aggregated result processing and cross-machine data synchronization. The remaining two modules are deployed on the web server. Specifically, the quality monitoring subsystem is built upon Flask, a lightweight web framework developed with Python, to implement an interactive web interface for online visualization of reconstructed physical quantities and  near-real-time system operational metrics, while the database constructed based on MySQL (Structured Query Language) adopts a three-level hierarchical storage structure categorized by Run, File and Task. This database uniformly archives complete runtime logs and provides persistent data support for  near-real-time data quality monitoring and subsequent inspection.

\begin{figure*}[!t]
  \centering
\includegraphics[width=0.9\linewidth]{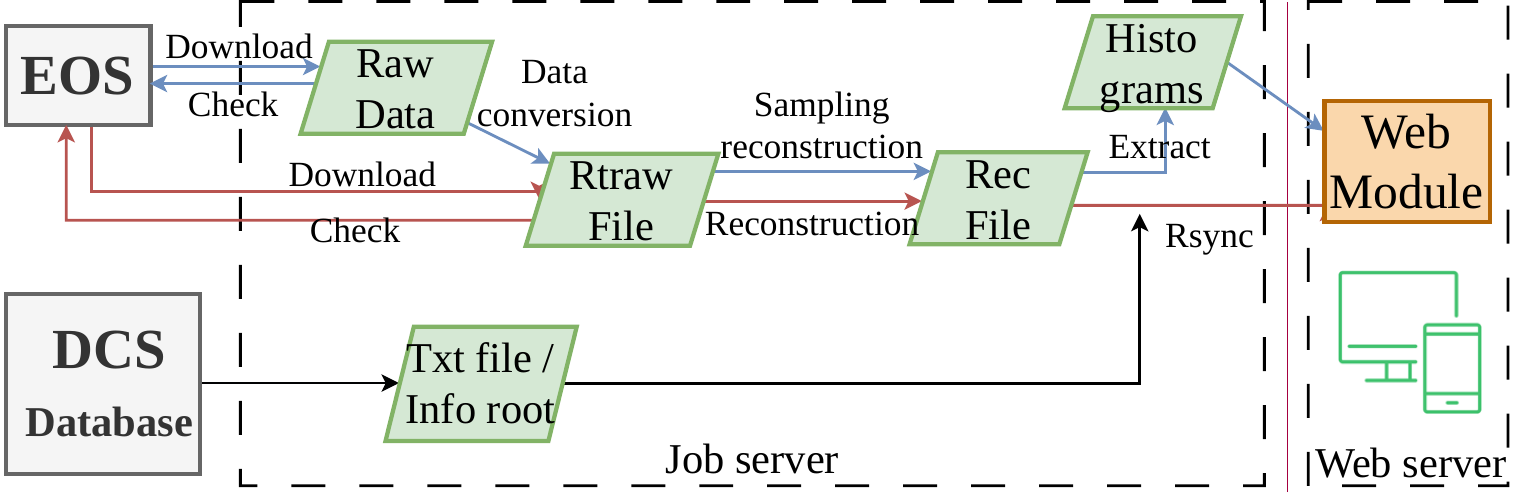}
  \caption{Near-real-time DQM data processing flow. Three distinct data processing workflows implemented in the system are illustrated. The blue pipeline corresponds to fast reconstruction processing, the red pipeline denotes small photomultiplier tube~(sPMT) data processing, and the black pipeline represents large photomultiplier tube~(LPMT) data processing.}
  \label{fig:dqm_data_process}
\end{figure*}
Figure~\ref{fig:dqm_data_process} illustrates the data processing pipeline of the near-real-time DQM system. The near-real-time DQM system realizes fully automated triggering and execution of tasks via Kafka, a distributed message queue, and the core processing logic for acquired data is encapsulated within dedicated job scripts that define a five-step pipeline covering raw data downloading through the generation of final results. 

After event data collected on site are transferred and archived at the IHEP Computing Center, the Kafka message queue delivers notification messages carrying metadata including file names, storage paths and timestamps to the near-real-time DQM system. The system automatically generates corresponding job scripts upon receiving these notifications and submits the scripts to a dedicated computing resource queue. While executing job scripts, the system fetches target data files from EOS, the distributed storage system deployed at IHEP according to the transmitted metadata, followed by a file integrity check that compares sizes of local copies and original EOS files; only files with consistent sizes are permitted to proceed to subsequent processing. Validated binary raw data are converted into standard ROOT raw~(rtraw) files to satisfy the input requirements of downstream reconstruction algorithms. From each rtraw file the system selects a fraction of the events and reconstructs only those, producing the reconstructed event files used for monitoring, with algorithms such as Optical Model Independent Likelihood REConstruction~(OMILREC)~\cite{Sun:2026abc}. Target physical observables and system runtime logs are extracted from reconstruction outputs and stored into histograms, which serve as the fundamental data source for  near-real-time web-based visualization.

Beyond the fast reconstruction processing described above, the near-real-time DQM system supports small photomultiplier tube (sPMT) data processing and large photomultiplier tube (LPMT) data processing. For sPMT data processing, the system directly processes rtraw files produced by the Keep Up Production (KUP) system~\cite{Yin:2025bff}. It invokes the relevant reconstruction algorithms to complete direct reconstruction and synchronizes all reconstruction results to the web server. As for LPMT data processing, the system builds a direct read access channel to the database of the Detector Control System (DCS)~\cite{Xie:2023gsj,Xie:2024pjk}, extracts critical operational parameters of the detector, and archives the extracted information in ROOT or TXT format for long-term storage.

\subsection{On-site Event Data Fast-Reconstruction Pipeline}
This pipeline corresponds to an automated data processing unit with modular architecture, consisting of five interrelated functional components: listener module, job module, monitor module, merger module and synchronizer module. It enables end-to-end automated processing covering the whole chain from data reception to result synchronization, fulfilling the predefined design target that all data reconstruction tasks finish within one hour after message triggering, followed by automatic synchronization of processed results to the web server. The responsibilities of each functional component are elaborated as follows. The listener module continuously subscribes to and retrieves notification messages delivered by the Kafka message queue, parses critical metadata including file names and storage paths, and forwards the extracted information to the job module for subsequent scheduling. Driven by three distinct reconstruction algorithms, the job module generates dedicated fast-reconstruction job scripts in accordance with parsed message contents, submits these tasks to the HTCondor computing cluster~\cite{THAIN2005Condor}, and schedules task execution via the exclusive resource queue reserved for near-real-time DQM services. To guarantee uninterrupted reconstruction pipelines, the monitor module maintains  near-real-time tracking of job running states and task completion signals, and triggers limited automatic resubmission for abnormally terminated jobs. After reconstruction tasks within a preset time window for a single run finish, the merger module aggregates and unifies all corresponding reconstruction outputs to produce graphical plots and auxiliary data files dedicated to data quality evaluation. Finally, the synchronizer module transfers the merged figures and processed result datasets to the web server, supplying fundamental data inputs required by the quality monitoring subsystem.

\subsection{Quality Monitoring Subsystem}
\begin{figure}[!htb]
	\centering
    \includegraphics[width=0.75\hsize]{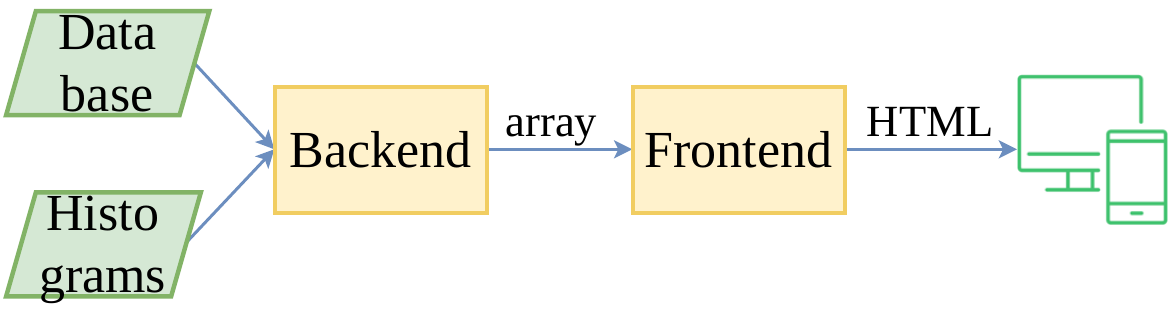}
	\caption{Schematic architecture of the quality monitoring subsystem, which consists of the backend data service layer and the frontend display layer.}
    \label{fig:web_server}
\end{figure}

The quality monitoring subsystem is mainly developed based on the Flask framework of Python and HyperText Markup Language~(HTML).
The Flask framework integrates the Jinja2 template engine, which can be used to generate dynamic HTML pages, and combined with Cascading Style Sheets~(CSS) and JavaScript, it can build a web interface with excellent interactivity and presentation effects.
For the developed web application, the Gunicorn~(Green Unicorn) server is adopted for deployment to ensure the stable operation of the system.
Figure~\ref{fig:web_server} shows the overall architecture of the near-real-time DQM web visualization system for JUNO:
the backend service retrieves data from the database and monitoring histograms, processes it into a structured array, and then transmits it to the frontend;
The frontend renders the data into an interactive visualization interface based on HTML technology, and provides efficient tool support for shift personnel to conduct data analysis and quality assessment.

\subsection{Database Design}
The database is constructed based on MySQL and adopts a three-level hierarchical storage architecture organized by Run, File and Task tiers, which archives system operational information from three corresponding dimensions: the full experimental run cycle, individual data files, and independent computing tasks. This database stores core metadata covering job running states, execution durations, categories of reconstruction algorithms, algorithm configuration parameters, and other auxiliary information, with detailed hierarchical design described below. The top-level Run tier centers on the complete experimental run period and records global processing information for each run, such as start timestamp, end timestamp and run classification. The middle File tier narrows down to the single-file granularity to store file-specific attributes including file name, total event statistics, reconstruction strategy, file processing state, as well as critical timestamps marking reconstruction, result merging and data update operations. The bottom Task tier targets individual task execution processes and logs detailed script runtime information containing job identifiers, storage paths of task scripts, task start and end times, and  near-real-time task running status.

\section{Design and Implementation of the Web Platform}
\label{sec:Design and Implementation of the Web Platform}

\subsection{Technical Implementation Scheme}
The Web visualization platform is the key carrier of the quality monitoring subsystem and the main interface for shift personnel to interact with the system. It is developed with a lightweight tech stack that balances stability,  near-real-time performance, and maintainability to support long-term stable operation.
\begin{itemize}
    \item \textbf{Backend}: Service built on the Python Flask framework. It receives frontend requests through routing interfaces, reads processed monitoring data from the database/files, organizes the format, and delivers it to frontend pages via the Jinja2 template engine.
    \item \textbf{Frontend}: Uses HTML as the key rendering carrier to build static page structures, realizes dynamic content rendering through template variables, and combines lightweight JavaScript for page timed refresh and asynchronous update to ensure  near-real-time monitoring.
\end{itemize}

This system boasts key features of being lightweight, stable and easy to maintain, as it can intuitively display reconstruction results, task status, histograms and other information to help users quickly judge data quality and system operating status.

\subsection{Web Layout and Key Functions}

The web platform of the near-real-time DQM system comprises three functional pages: the Home page, the Channel Quality page, and the LS Filling page. With clear positioning and distinct functional focuses, these pages fully address two core requirements: near-real-time monitoring of detector operation and long-term performance tracking of PMTs.

\begin{figure}[!htb]
	\centering
    \includegraphics[width=0.99\hsize]{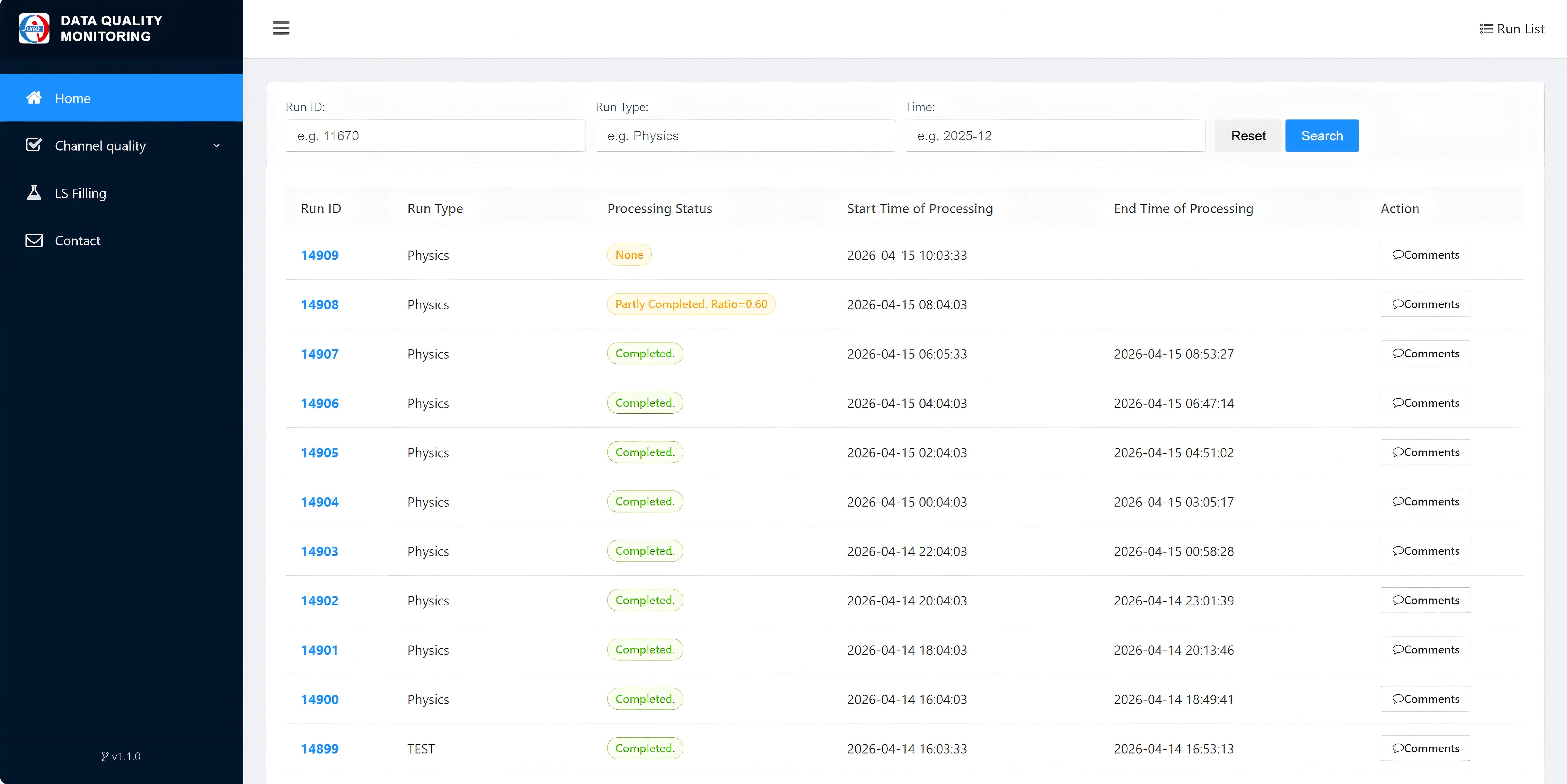}
	\caption{Homepage of near-real-time DQM web interface. The menu bar is located on the left, which contains buttons such as Home and Channel quality. The search box is in the upper right corner, supporting searches by run number, status, and other criteria. Basic information including run duration and run status is displayed in the lower right area.}
    \label{fig:Home_page}
\end{figure}
\begin{figure}[!htb]
	\centering
    \includegraphics[width=0.75\hsize]{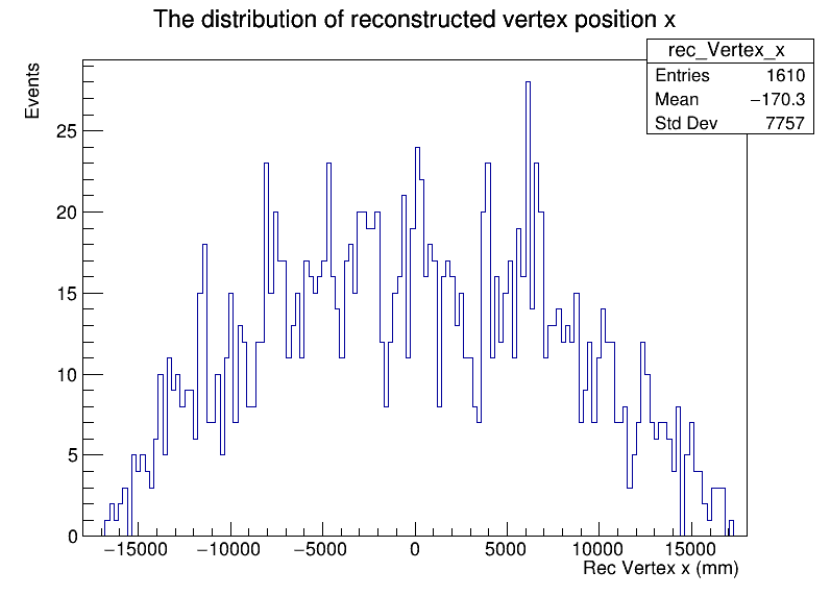}
	\caption{Distribution of event vertex reconstruction results for a simulated event sample. The horizontal axis represents the reconstructed x-position of events in the central detector, and the vertical axis represents the number of events.}
    \label{fig:Reconstruction_v2}
\end{figure}

\begin{table*}[ht!]
\centering
\caption{Monitoring information generated by near-real-time DQM in data processing for near-real-time monitoring of detector performance and data quality}
\label{tab:dqm_monitor}
\setlength{\tabcolsep}{10pt}
\renewcommand{\arraystretch}{1.5}
\begin{tabular}{l l c}
\toprule
\multicolumn{1}{c}{Level} & \multicolumn{1}{c}{Type} & \multicolumn{1}{c}{Monitoring information} \\
\midrule
\multirow{3}{*}{run-level}
& Reconstruction & \parbox[t]{9cm}{\raggedright Reconstructed deposited energy, energy quality and vertex position information of events by three algorithms} \\
& PMT & \parbox[t]{9cm}{\raggedright DCR and HV information of CD LPMT, WP LPMT and AtmNu LPMT, and DCR information of CD sPMT} \\
\midrule
\multirow{3}{*}{long-term}
& PMT & \parbox[t]{9cm}{\raggedright DCR, HV and channel status (Bad/Good) information of CD LPMT, CD sPMT and WP LPMT, together with PMT off information of CD LPMT} \\
& LS filling & \parbox[t]{9cm}{\raggedright Near-real-time monitoring during the liquid scintillator filling phase} \\
\bottomrule
\end{tabular}
\end{table*}

As illustrated in Fig.~\ref{fig:Home_page}, the Home page is centered on a run list, which presents key operational information of each run including run number, run type, processing status, and so on. The system adopts color coding to distinguish different processing statuses: fully completed runs are marked in green, while partially completed runs are marked in orange-yellow for rapid identification. A navigation menu bar on the left allows switching between different monitoring pages, and a search bar on the top right supports filtered queries by run number, run type, and time range. Clicking the run number of any entry in the list redirects to the dedicated monitoring detail page of the corresponding run, which contains sub-modules such as reconstructed event monitoring and PMT status monitoring.

The core monitoring contents of the system are summarized in Table~\ref{tab:dqm_monitor}. The run-level reconstructed event monitoring page visualizes the distributions of physical quantities including vertex position, reconstructed energy, and momentum of reconstructed events. Taking Fig.~\ref{fig:Reconstruction_v2} as an example, it exhibits the distribution of reconstructed event vertices along the x-axis of the detector based on simulation data, which intuitively reflects the spatial distribution characteristics of reconstructed events. For experimental real data, the system integrates results from three reconstruction algorithms, enabling cross-comparison of reconstruction outputs from different algorithms. The run-level PMT status monitoring page displays operational parameters such as dark count rate (DCR), a core metric characterizing PMT noise level defined as the spontaneous counting rate of a PMT in the absence of incident light, and high voltage (HV) for large PMTs (LPMTs) and small PMTs (sPMTs) in the Central Detector (CD), LPMTs in the Water Pool (WP) detector, and atmospheric neutrino (AtmNu) PMTs, achieving fine-grained status monitoring within a single data-taking period.

The Channel Quality page focuses on long-term performance monitoring of PMT status, covering three categories of PMTs: CD LPMTs, CD sPMTs, and WP LPMTs. This page continuously tracks the long-term evolution trends of critical parameters including DCR, HV, and channel status (good/bad), documents the historical variation patterns of detector performance, and facilitates the identification of abnormal operating conditions of PMT devices.

The LS Filling page is purpose-built for the critical engineering phase of liquid scintillator filling in the experiment. It performs near-real-time monitoring and visualization of the filling progress and status, providing intuitive data support for process management and progress tracking during this crucial stage.

On-duty shift personnel can conduct full-process data quality inspection through this platform: they quickly obtain the processing progress and overall status of each run on the Home page and retrieve various monitoring distribution plots as required; compare event distribution results from multiple reconstruction algorithms on the reconstructed event monitoring page to perform a preliminary assessment of data quality; verify the DCR and HV parameters of PMTs in each detector on the PMT status page to judge whether faults or instabilities occur during data acquisition; and track the long-term variations of key PMT parameters and bad channel conditions on the Channel Quality page, so as to detect detector operation anomalies in time and respond to and handle alarms accordingly.

\section{Performance}
\label{sec:Performance}

\subsection{Hardware Configuration}
The hardware deployment of the JUNO near-real-time DQM system is divided into two parts: core servers and dedicated computing resources for reconstruction. The hardware configuration balances stability, computing efficiency, and scalability to meet the demands of rapid data reconstruction and  near-real-time monitoring.

\subsubsection{Key Servers}
The key functions of the system are deployed on two Dell PowerEdge R740 rack servers, namely a job server and a web server. To guarantee system operation security, these two servers are isolated by a firewall and configured with exactly the same hardware parameters. Both servers run on the AlmaLinux operating system, equipped with an Intel(R) Xeon(R) Silver 4214R processor operating at 2.40 GHz. Each server supports 48 threads in total, with a hardware configuration of 12 cores per socket and 2 threads per core. Besides, each server is equipped with 125 GB of memory and a total disk capacity of around 5 TB. In terms of functional deployment, the data fast-reconstruction subsystem is arranged on the job server, whereas the data quality monitoring subsystem and the supporting database are deployed on the web server.

\subsubsection{Dedicated Reconstruction Computing Resources}
The system is equipped with around 1000 dedicated CPU cores for fast event reconstruction, which are deployed on Lenovo ThinkSystem SD630 V2 high-density computing servers. Each computing node adopts the Intel 64-bit x86 architecture and is configured with dual Intel Xeon Platinum 8358P processors. Each processor contains 32 physical cores with a base frequency of 2.6 GHz and a thermal design power of 240 W. In addition, every server is equipped with 256\,GB of memory as the standard hardware configuration.

Key capability: efficiently supports large-scale parallel data reconstruction tasks.

\subsection{Software Performance}
To validate that the near-real-time DQM system meets its design goal of completing data reconstruction within 1~hour, we evaluated the processing performance using Run 13428, a typical physics run with a duration of approximately 2~hours. The system processes three types of jobs: reconstruction, sPMT monitoring, and LPMT monitoring. Reconstruction and sPMT jobs are triggered by raw data files transferred from EOS, while LPMT data are retrieved directly from the DCS database after being calculated by the front-end electronics FPGA.
\begin{figure}[!htbp]
	\centering
    \includegraphics[width=0.85\hsize]{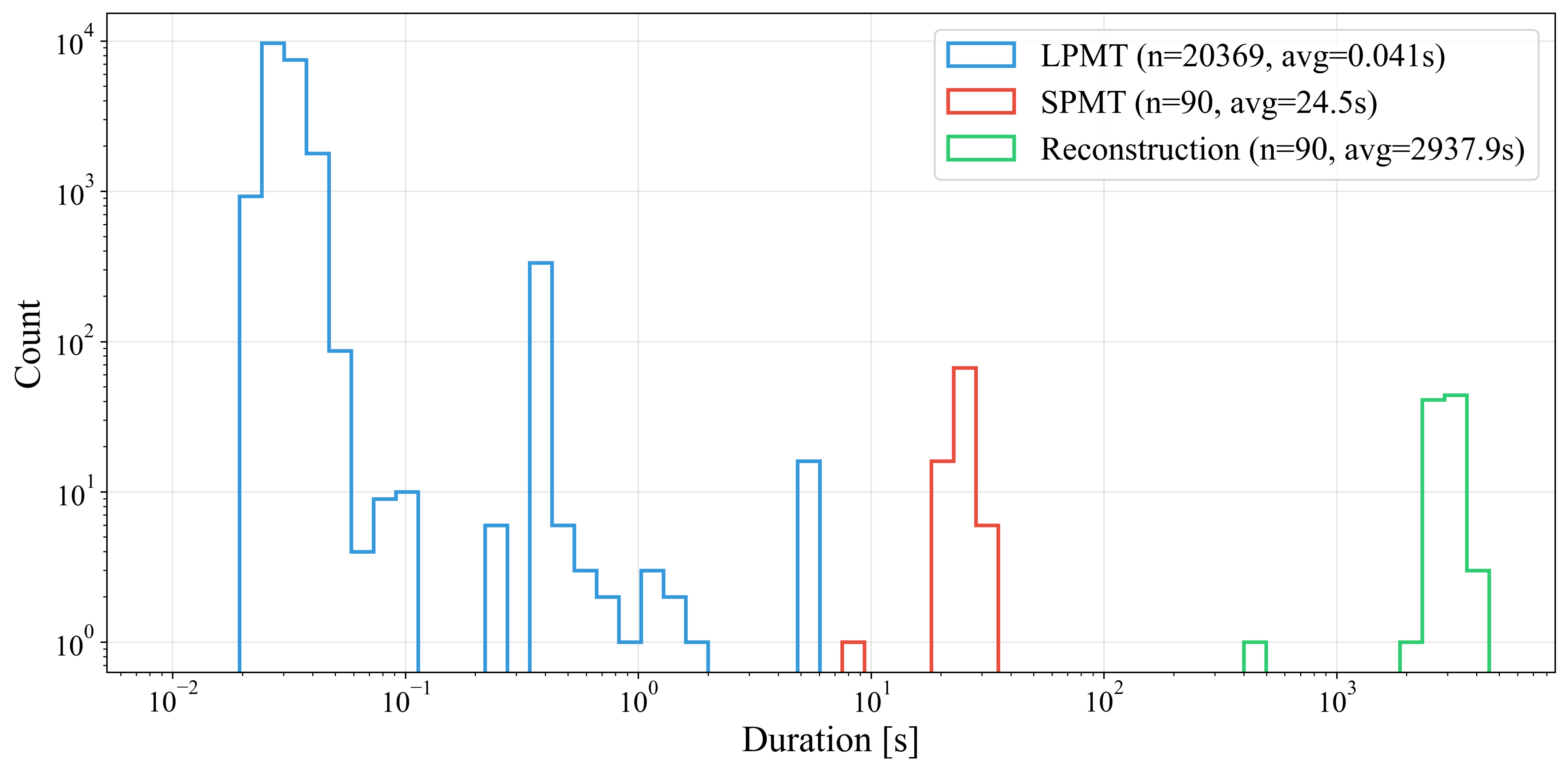}
	\caption{Distribution of single-job processing time for three job types in Run 13428. The vertical axis represents the number of tasks, and the horizontal axis denotes time. The single-task processing times of the fast reconstruction processing, sPMT data processing and LPMT data processing workflows are represented by the green, red and blue lines respectively.}
	\label{fig:job_duration}
\end{figure}

Figure~\ref{fig:job_duration} shows the distribution of single-job processing time for each job type. Reconstruction jobs, each reading one raw data file of approximately 5 GB and reconstructing only the sampled events, have the longest processing time with an average of about 49 minutes. sPMT monitoring jobs complete much faster, averaging approximately 30 seconds per file. LPMT monitoring jobs, processed in parallel by GCU units, require less than 1 second on average.

\begin{figure}[!htbp]
	\centering
	\includegraphics[width=0.95\linewidth]{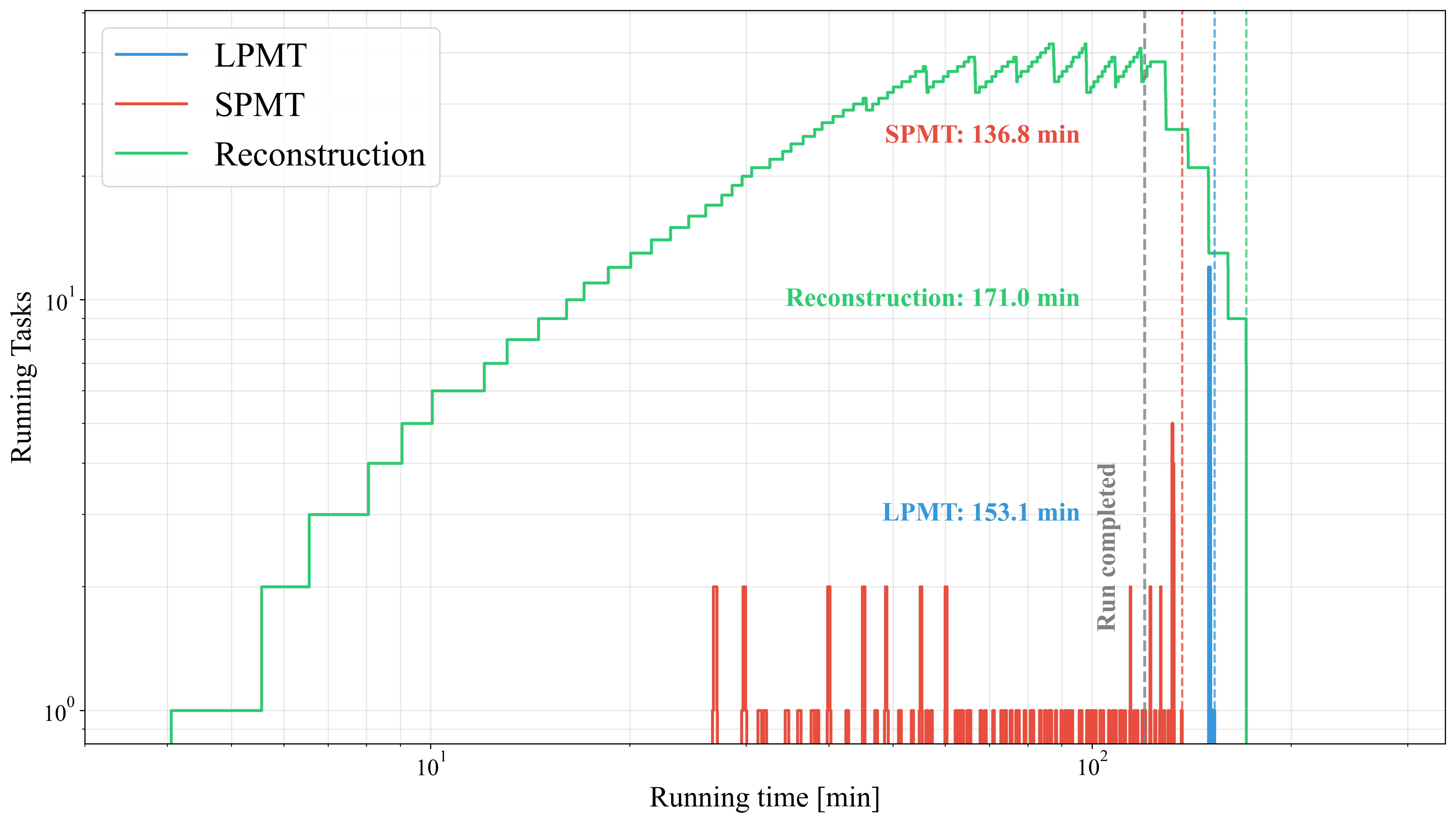}
	\caption{Job processing progress for Run 13428: running tasks over time. The vertical axis stands for the number of running tasks and the horizontal axis represents time. Under real data-taking operation conditions, the green, red and blue lines respectively illustrate the completion status over time of single tasks in the fast reconstruction processing, sPMT data processing and LPMT data processing workflows.}
	\label{fig:remaining_task}
\end{figure}

Figure~\ref{fig:remaining_task} illustrates the number of remaining tasks over time during Run 13428. The results demonstrate that job processing proceeds synchronously with data acquisition, with each file being processed automatically upon arrival. sPMT and reconstruction tasks are completed shortly after the run ends, while LPMT tasks experience a slight delay~(0--1~hour) due to the synchronization latency of the offline database. Overall, for a 2-hour physics run, all monitoring tasks are completed within approximately 1~hour after the run ends, successfully meeting the  near-real-time requirements of online data quality monitoring.

\section{Summary}
The JUNO near-real-time DQM system is designed and developed according to the data-taking requirements and detector characteristics of the JUNO experiment. It has achieved full-process implementation from hardware deployment, software framework, data processing to visualization display. With a clear architecture, stable performance, and complete functions, the system has reached its design goal of 1-hour fast reconstruction and can satisfy the key demands of experimental data quality monitoring.

As an important support for the JUNO experiment, the system not only realizes near-real-time data quality monitoring and full-process detector status tracking, but also provides a high-quality data foundation for physics research. In the future, functions will be continuously optimized to meet the operational requirements of the experiment. For instance, the event display~\cite{You:2017zfr,Zhu:2018mzu,Zhu:2020yti,Zhang:2020jkg,Huang:2020frr,Li:2024pox,Liao:2024bso,zeng2025,Huang:2025uzj} function will be integrated into the near-real-time DQM website to further enhance automation and intelligence, thereby providing reliable support for the long-term stable operation of the JUNO experiment and the delivery of physics results.

\section*{Acknowledgments}

This work is supported by the National Natural Science Foundation of China (Grant Nos. 12575211, 12175321, 11975021, 11675275), Strategic Priority Research Program of the Chinese Academy of Sciences (No. XDA10010900).

\printbibheading[heading=bibintoc]
\printbibliography[heading=none]

\typeout{get arXiv to do 4 passes: Label(s) may have changed. Rerun}
\end{document}